\documentclass[aps,10pt,showpacs,nofootinbib,eqsecnum,prd,twocolumn,superscriptaddress]{revtex4-1}
\usepackage{epsfig}  
\input{epsf}
\usepackage{graphicx}
\usepackage{amsmath}
\usepackage{amssymb}
\usepackage{marginnote}
\usepackage{booktabs}
\usepackage{multirow}
\usepackage{subcaption}  
\usepackage[colorlinks=true, linkcolor=blue, citecolor=blue, urlcolor=black]{hyperref}
\usepackage{ulem}
\usepackage{orcidlink}
\usepackage[utf8]{inputenc}
\usepackage{pgfplots}
\DeclareUnicodeCharacter{2212}{−}
\usepgfplotslibrary{groupplots,dateplot}
\usetikzlibrary{patterns,shapes.arrows}
\pgfplotsset{compat=newest,every axis plot/.append style={line width=2.8pt}}
\def\beq{\begin{equation}}
\def\eeq{\end{equation}}
\def\beqa{\begin{eqnarray}}
\def\eeqa{\end{eqnarray}}

\begin{document}

\title{Kinetic Theory of Chirally Birefringent Plasmas: Instabilities, Screening, and Thermal Effects}

\author{Carlisson Miller\orcidlink{0000-0003-4185-8356}} 
\email{cmc.pereira@unesp.br/millercarlisson@gmail.com}
\affiliation{Instituto de F\'{\i}sica Te\'orica, Universidade Estadual Paulista, Rua Dr. Bento Teobaldo Ferraz, 271 - Bloco II, 01140-070 S\~ao Paulo, SP, Brazil}

\author{Filipe S. Ribeiro\orcidlink{0000-0003-4142-4304}} 
\email{filipe99ribeiro@hotmail.com, filipe.ribeiro@ufma.br}
\affiliation{Programa de P\'{o}s-graduaç\~{a}o em F\'{i}sica, Universidade Federal do Maranhão, Campus Universitário do Bacanga, 65080-805 São Luís, Maranhão, Brazil}
\affiliation{Coordenação do Curso de Física Bacharelado, Universidade Federal do Maranh\~{a}o, Campus Universit\'{a}rio do Bacanga, S\~{a}o Lu\'is, Maranh\~ao 65080-805, Brazil}
\author{Manoel M. Ferreira Jr.\orcidlink{0000-0002-4691-8090}}
\email{manojr.ufma@gmail.com, manoel.messias@ufma.br}
\affiliation{Programa de P\'{o}s-graduaç\~{a}o em F\'{i}sica, Universidade Federal do Maranhão, Campus Universitário do Bacanga, 65080-805 São Luís, Maranhão, Brazil}
\affiliation{Coordenação do Curso de Física Bacharelado, Universidade Federal do Maranh\~{a}o, Campus Universit\'{a}rio do Bacanga, S\~{a}o Lu\'is, Maranh\~ao 65080-805, Brazil}

\begin{abstract}
We investigate the thermal corrections to the transverse electric response of a birefringent plasma within the framework of the classical Vlasov equation. The birefringence effect is effectively modeled through a chiral electrodynamics formulation that introduces anisotropy via parity breaking. Our analysis shows that self-consistent LCP modes become increasingly unstable as the birefringence parameter grows, but their stability is restored with rising temperature. Furthermore, by evaluating the transverse dielectric permittivity, we demonstrate that the plasma response for the LCP mode acquires an antiscreening contribution induced by the birefringence parameter, which competes with the standard thermal screening. In contrast, the response of the RCP mode is reinforced by the birefringence parameter, leading to enhanced screening.
\end{abstract}

\maketitle


\section{Introduction}

Relativistic plasmas endowed with a chiral asymmetry between right- and left-handed fermions have attracted growing interest over the last decade, appearing in systems as diverse as Dirac and Weyl semimetals in condensed matter~\cite{a56b3957243d4e939e087f9a9b72e151}, the quark-gluon plasma produced in heavy-ion collisions~\cite{Kharzeev:2007jp}, and the primordial plasma of the early Universe~\cite{Tashiro:2012mf, Boyarsky:2011uy}. The common thread linking these systems is the chiral anomaly: whenever a chiral chemical potential $\mu_5$, quantifying the imbalance between right- and left-handed fermion densities, coexists with a magnetic field $\mathbf{B}$, an extra axial current $\mathbf{j} = e^2\mu_5\mathbf{B}/(2\pi^2 c)$ is generated, a phenomenon known as the chiral magnetic effect (CME) \cite{KHARZEEV2014133}. Once this anomalous contribution is added to the electric current, the Maxwell equations themselves are modified, giving rise to what is termed \textit{anomalous electrodynamics} \cite{Gorbar:2016qfh}, with direct consequences for the self-consistent evolution of helical magnetic fields, the transfer of energy between fermionic and electromagnetic degrees of freedom, and the emergence of genuinely new, parity-odd plasma instabilities~\cite{Akamatsu:2013pjd}.

Because strongly magnetized relativistic plasmas are ubiquitous in astrophysics, it is natural to ask where the chiral anomaly may leave an observable imprint on compact astrophysical sources. Both neutron stars and black holes are surrounded by magnetospheres filled with relativistic electron-positron plasma, and in the case of pulsars and magnetars this plasma is continuously replenished, in the vacuum gap regions of the magnetosphere, by pair cascades triggered by curvature and synchrotron photons in the ultra-strong magnetic field of the star, which can reach $10^{15}$~G or more~\cite{Gorbar:2021tnw}. Under such conditions the chiral anomaly can generate a sizable chiral charge density, potentially seeding a chiral plasma instability capable of producing circularly polarized electromagnetic radiation from radio to near-infrared frequencies, with possible implications for the still poorly understood emission mechanism of fast radio bursts~\cite{Petroff:2019tty}. In contrast, the much weaker fields threading the magnetospheres of supermassive black holes in active galactic nuclei render the induced chiral asymmetry negligible~\cite{Beskin:2010iba}, which shows that the relevance of anomalous transport is tied to the local field strength and particle content of the astrophysical environment under consideration, rather than being a universal feature of every magnetized plasma.

While interstellar and circumstellar plasmas are frequently treated under the cold-plasma approximation -- an assumption also adopted in previous studies of chiral Maxwell-Carroll-Field-Jackiw (MCFJ) plasmas \cite{PhysRevD.107.096018, PhysRevD.109.076003, Ribeiro_2025} -- such a description is not appropriate for the environments discussed above. The electron-positron pairs populating pulsar and magnetar gaps are produced ultrarelativistically by cascades and therefore carry an intrinsic energy spread that cannot be neglected, and the same holds for plasma reheated by magnetic reconnection or shocks in the vicinity of compact objects. A genuinely finite-temperature kinetic description is thus required to capture how thermal spread competes with the anomaly-induced anisotropy in setting the plasma response and its stability, which motivates casting the problem directly in terms of the classical Vlasov equation rather than a cold-fluid closure.

To incorporate the chiral asymmetry into the electromagnetic sector without resorting to the full chiral kinetic theory, we adopt the phenomenological Maxwell-Carroll-Field-Jackiw (MCFJ) electrodynamics \cite{PhysRevD.41.1231}, defined by the Lagrangian
\begin{align}
	\mathrm{{\mathcal{L}}}=-\frac{1}{4}F^{\mu\nu}F_{\mu\nu}    + \frac{1}{4}%
	\epsilon^{\mu\nu\alpha\beta}V_{\mu}A_{\nu}F_{\alpha
		\beta}   ,\label{eq:MCFJMATTER}
\end{align}
where $V_{\mu}$ is a fixed background 4-vector that defines the CPT-odd photon sector of the Standard Model Extension \cite{PhysRevD.55.6760, PhysRevD.58.116002}. For a purely timelike background, $V_{\mu} = (V^0, \mathbf{0})$, the resulting magnetic current $\mathbf{J}_{B} = V^{0}\mathbf{B}$ in the modified Amp\`ere's law plays the same structural role as the CME current $e^2\mu_5\mathbf{B}/(2\pi^2 c)$, so that $V^0$ can be regarded as an effective proxy for the chiral chemical potential $\mu_5$ without the need to solve the full chiral kinetic theory. This effective description has already been shown to induce optical activity, birefringence, and parity-odd instabilities in cold, magnetized and unmagnetized chiral plasmas \cite{PhysRevD.107.096018, PhysRevD.109.076003, Ribeiro_2025}, but its interplay with thermal effects, essential for the hot, relativistic pair plasmas found in pulsar and magnetar magnetospheres, has not yet been addressed.

In this paper we investigate the thermal corrections to the transverse dielectric response of such a chiral plasma using the classical Vlasov equation coupled to the MCFJ electrodynamics with a purely timelike background $V^0$. By treating $V^0$ as an effective measure of the underlying chiral asymmetry, we study how temperature competes with the anomaly-induced anisotropy in determining the stability and the dielectric response of the two circularly polarized modes, thereby connecting the cold, idealized treatments of chiral MCFJ plasmas to the hot, relativistic conditions realized in strongly magnetized astrophysical environments.

\section{Vlasov equation and chiral electrodynamics}
\label{sec:model}

The Vlasov equation describes the evolution of the distribution function \( f(\mathbf{r}, \mathbf{v}, t) \) of a collisionless plasma\footnote{ Collisionless dynamics means that particle interactions are dominated by collective electromagnetic fields rather than binary collisions. } in phase space. It is a fundamental equation in plasma physics and kinetic theory, given by:
\begin{eqnarray}
\frac{\partial f}{\partial t} + \mathbf{v} \cdot \nabla_{\mathbf{r}} f + \frac{\mathbf{F}}{m} \cdot \nabla_{\mathbf{v}} f = 0,
\label{vlasov_eq}
\end{eqnarray}
where \( f(\mathbf{r}, \mathbf{v}, t) \) is the distribution function representing the probability density of finding particles at position \( \mathbf{r} \) and time \( t \), with velocity \( \mathbf{v}\).  The term \( {\partial f}/{\partial t} \) represents the explicit time evolution of the distribution function, while \( \mathbf{v} \cdot \nabla_{\mathbf{r}} f \) describes the convection of particles in physical space due to their velocity. The last term,  \( \frac{\mathbf{F}}{m} \cdot \nabla_{\mathbf{v}} f \), accounts for the effect of forces acting on the particles, modifying their velocity. These forces in a plasma have electromagnetic identity, being typically given by the Lorentz force:
\begin{eqnarray}
\mathbf{F} = q (\mathbf{E} + \mathbf{v} \times \mathbf{B}),
\label{lorentz_force}
\end{eqnarray}
where \( q \) is the charge of the particles, \( \mathbf{E} \) and  \( \mathbf{B} \) are the electric field and magnetic field, respectively. At thermodynamical equilibrium, the fields are null and the distribution function follows the  Maxwell–Boltzmann distribution
\begin{equation}
f_{eq} (v) = \frac{1}{(2\pi)^{3/2} v_T^3} \exp\left({-\frac{v^2}{2 v_T^2}} \right),
\label{maxwell_boltz_pdf}
\end{equation}
where the thermal speed, $v_T^2 = k_B T / m$, represents the characteristic random velocity of the particles. Most particles will have speeds on the order of  $v_T$, while much faster or slower ones are exponentially rare. 

As anticipated before, to describe the electromagnetic dynamics, we will use a modified version of Maxwell's electrodynamics in which chiral effects emerge effectively. For this purpose, we will adopt here the Maxwell–Carroll–Field–Jackiw (MCFJ) theory with only nonzero timelike component $V^0$. 
In the context of this paper, it will be used as an effective framework to incorporate the physical origin of birefringence. From the MCFJ
Lagrangian~\eqref{eq:MCFJMATTER}, we obtain the modified Ampère´s equation
\begin{eqnarray}
\nabla \times \mathbf{B} - \frac{1}{c^2}\partial_t \mathbf{E} = - V^0 \mathbf{B} + \mu \mathbf{J},
\label{mcfj_ampere}
\end{eqnarray}
The Faraday's law,
\begin{eqnarray}
\nabla \times \mathbf{E} + \partial_t  
\mathbf{B}= 0 ,
\label{mcfj_faraday}
\end{eqnarray}
as well known, remains unaffected by the modification.
By manipulating the above equations, we obtain the wave equation for the electric field, as follows
\begin{eqnarray}
-\partial_{j}^2 E^{i} + \partial_{i} \partial_{j} E^{j} + \partial_{t}^{2} E^{i} + V_0 \epsilon^{ijl}\partial_{j} E^{l} + \partial_t J^{i} = 0,
\label{electric_wave1}
\end{eqnarray}
where the $V_0$ parameter couples to the rotational of the electric field, indicating chirality that leads to birefringence. In other words, this parameter favors modes with helicity (circular polarization). In this paper, we named $V_0$ as the chiral parameter.

To investigate the fundamental properties of plasma dynamics described by the Vlasov equation coupled with modified MCFJ equations, it is convenient to rewrite them in a dimensionless form. This procedure not only reduces the number of physical parameters in the equations, but also allows for the identification of the natural scales of the system, such as the plasma frequency and thermal velocity. Moreover, the dimensionless form facilitates comparative analysis across different physical regimes and highlights the relative importance of various effects, such as birefringence. In numerical simulations, as we will see, dimensionless form also helps to avoid scaling issues, improving computational stability and accuracy. For these reasons, we present the equations below in their dimensionless form, with all physical quantities expressed in terms of characteristic plasma scales.
\begin{align}
t &= \frac{\bar t}{\omega_p}, &
\mathbf{r} &= \frac{c}{\omega_p} \mathbf{\bar r}, &
\mathbf{v} &= v_T \mathbf{\bar v}, \nonumber\\
\mathbf{E} &= E_0 \mathbf{\bar E}, &
\mathbf{B} &= B_0 \mathbf{\bar B}, &
\mathbf{J} &= J_0 \mathbf{\bar J}, \nonumber\\
f &= f_0 \bar f , &
V^{0} &= \frac{\omega_p}{c} \bar V^{0}, &
\mathbf{V} &= \frac{\omega_p}{c} \mathbf{\bar V},
\end{align}
where we have defined 
\begin{align}
E_0 &= \frac{m v_T \omega_p}{q}, &
B_0 &= \frac{E_0}{c}, &
J_0 &= q v_T, \nonumber\\
f_0 &= \frac{1}{v_T^3}, &
c^2 &= \frac{1}{\mu \epsilon} .
\end{align}
After some algebraic manipulations, we obtain the dimensionless Vlasov equation,
\begin{eqnarray}
\frac{\partial \bar f}{\partial \bar t} + \frac{v_T}{c}\mathbf{\bar v} \cdot \nabla_{\mathbf{\bar r}} \bar f + 
(\mathbf{\bar E} + \frac{v_T}{c} \mathbf{\bar v } 
\times \mathbf{\bar B } ) \cdot \nabla_{\mathbf{\bar v}} \bar f = 0,
\end{eqnarray}
and the dimensionless wave equation for the electric field becomes
\begin{eqnarray}
-\bar \partial_{j}^2 \bar E^{i} + \bar \partial_{i} \bar\partial_{j} \bar E^{j} + 
\bar\partial_{t}^{2} \bar E^{i} + \bar V_0 \epsilon^{ijl}\bar\partial_{j} \bar E^{l} + \bar\partial_t \bar J^{i} = 0.
\end{eqnarray}

\subsection{Perturbations and Linearization}

In this work, we consider small perturbations of the plasma around an equilibrium state. To this end, we assume that the particle distribution can be decomposed into a stationary, isotropic equilibrium part and a small time- and space-dependent perturbation. We then perform the linearization procedure of the Vlasov equation and the wave equation from modified Maxwell’s theory, aiming to study the evolution of these perturbations and to understand the mechanisms of energy exchange between particles and electromagnetic fields. Thus, we consider small deviations from the equilibrium state, as follows
\begin{eqnarray}
\bar f(r, v, t) = \bar f_{eq}(v) + \delta \bar f(r, v, t), \\ 
\mathbf{\bar E}(r, t) = \delta \mathbf{\bar E}(r,t), \\
\mathbf{\bar B}(r, t) = \delta\mathbf{\bar B}(r,t),
\label{perturb_expansion}
\end{eqnarray}
where the plasma is homogeneous and isotropic at equilibrium, configuration in which the distribution 
of charges and currents is such that the average electric and magnetic fields cancel out. At first order, the dimensionless Vlasov equation becomes
\begin{eqnarray}
\frac{\partial \delta \bar f}{\partial \bar t} + \frac{v_T}{c} \mathbf{\bar v} \cdot \nabla_{\mathbf{\bar r}} \delta \bar f + 
(\mathbf{\bar E} + \frac{v_T}{c} \mathbf{\bar v } 
\times \mathbf{\bar B } ) \cdot \nabla_{\mathbf{\bar v}} \bar f_{eq} = 0 
\label{linear_vlasov1}
\end{eqnarray}
while the dimensionless wave equation is
\begin{eqnarray}
-\bar\partial_{j}^2 \bar E^{i} + \bar\partial_{i} \bar\partial_{j} \bar E^{j} + \bar\partial_{t}^{2} \bar E^{i} + \bar V_0 \epsilon^{ijl}\bar\partial_{j} \bar E^{l} + \bar\partial_t \bar J^{i} = 0,
\label{linear_wave1}
\end{eqnarray}
where the first-order perturbed current density is defined as 
\begin{eqnarray}
\bar J^{i} = \int d^3 \bar v \bar v^{i} \delta \bar f(\bar r, \bar v, \bar t).
\label{densities}
\end{eqnarray}

It is worth noting that, due to the rotational symmetry of the Maxwell distribution, its gradient in velocity space is always parallel to the velocity itself, that is, $ \nabla_{\mathbf{\bar v}} \bar f_{eq} \parallel  \mathbf{\bar v }$. This explains why the scalar product involving $\mathbf{\bar v} \times \mathbf{\bar B}$ and the distribution’s gradient vanishes. This reflects the physical fact that the magnetic field only changes the direction of particle velocities, without altering their magnitude, and preserving the distribution form.

The perturbations fields are assumed to be given by 
\begin{eqnarray}
\delta \bar f(\bar r, \bar v, \bar t) = \text{Re}
\left[\delta \bar f(k, v, t) \exp{i\bar k\bar r}\right], 
\\
\bar E^{i}(r, t) = \text{Re}
\left[\bar E^{i}(\bar k, \bar t) \exp{i\bar k\bar r}\right],
\label{pert_fields1}
\end{eqnarray}
where the $\bar k$ is the wavenumber in the $\bar r$-direction. So, the linearized Vlasov equation \eqref{linear_vlasov1} and the linearized wave equation \eqref{linear_wave1} take the form, 
\begin{eqnarray}
\frac{\partial \delta \bar f_{k}}{\partial \bar t} +
i\frac{v_T}{c} (\mathbf{\bar k}\cdot\mathbf{\bar v}) \delta \bar f_{k} +
\mathbf{\bar E}_{k} \cdot \nabla_{\mathbf{\bar v}} \bar f_{eq} = 0,
\label{linear_vlasov2}
\end{eqnarray}

\begin{eqnarray}
\bar k_{j}^2 \bar E_{k}^{i} - \bar k^{i} \bar k_{j} \bar E_{k}^{j} + \bar \partial_{t}^{2} \bar E_{k}^{i} + i \bar V_0 \epsilon^{ijl} \bar k_{j} \bar E_{k}^{l} + \bar\partial_t \bar J_{k}^{i} = 0.
\label{linear_wave2}
\end{eqnarray}
For time component, we now employ the Laplace transform, rather than the Fourier transform, to rewrite the wave equation\footnote{The Laplace transform is particularly well-suited for problems involving initial value conditions and systems that evolve causally from a defined starting point (e.g., $t=0$)~\cite{10.1063/5.0227622}. The Laplace transform has the property
\begin{eqnarray}
\mathcal{L} (f')(s) = s \mathcal{L} (f)(s) - f(0) .
\nonumber
\end{eqnarray}
}
, written as
\begin{eqnarray}
\delta \bar f(\bar k,\bar v, \bar t) = \int_{L} \frac{d\bar\omega}{2\pi} \delta \bar f(\bar k, \bar v, \bar \omega) e^{-i\bar \omega t},
\label{inverse_laplace}
\end{eqnarray}
where we use $s=-i\omega$, being $s$ the traditional variable commonly used in the conventional Laplace transforms, and the Laplace contours $L$ is one that needs to pass above all poles of $\bar f(\bar k, \bar v, \bar \omega)$ on the complex $\omega$-plane. After applying the Laplace transform \eqref{inverse_laplace} to Eq.~\eqref{linear_vlasov2},  it yields
\begin{eqnarray}
\delta \bar f (\bar k, \bar v, \bar \omega) = -
\frac{\bar\partial_{l} \bar f_{eq}}{i(\gamma\mathbf{\bar k}\cdot\mathbf{\bar v} - \bar\omega)}
\bar E^{l} (\bar k, \bar \omega),
\label{linear_vlasov3}
\end{eqnarray}
with $\gamma = v_T/c$. We also assume that all initial perturbations are zero.

The electric and magnetic fields fulfill the same inverse Laplace structure as that in \eqref{inverse_laplace}, that applied to the wave equation in Eq.~\eqref{linear_wave2} and making use of \eqref{linear_vlasov3}, leads to the equation
\begin{eqnarray}
\Sigma^{il}(\bar k,\bar\omega)
\bar E^{l} (\bar k, \bar \omega) = 0,
\label{electric_wave2}
\end{eqnarray}
where $\Sigma^{il}(\bar k,\bar\omega) = \bar k^2 \delta^{il} - \bar k^{i} \bar k^{l} 
-\bar\omega^2 \varepsilon_{T}^{il}$ is the wave operator  
and the dimensionless thermal dielectric permittivity, $\varepsilon_{T}^{il}$, is given by
\begin{eqnarray}
\varepsilon_{T}^{il} = \delta^{il}
+ \frac{1}{\bar\omega} \int d^3 \bar v \bar v^{i}
\bar v^{l}
\frac{\bar f_{eq}(\bar v)}{(\gamma\mathbf{\bar k}\cdot\mathbf{\bar v} - \bar\omega)} + 
\Delta \varepsilon^{il}(\bar\omega,\mathbf{\bar k})
\label{dieletric_permm}
\end{eqnarray}
with the additional term,
\begin{equation}
    \Delta \varepsilon^{il}(\bar\omega,\mathbf{\bar k}) 
    = i \bar V_0 \, \epsilon^{ilj} \frac{\bar k^j}{\bar\omega^2},
\label{dieletric_permm_extra}
\end{equation}
containing the chiral contribution.
Physically, the dielectric permittivity $\varepsilon_{T}$ describes the plasma’s self-consistent response to its own electromagnetic fluctuations. It determines how collective oscillations evolve and under which conditions the system supports propagating modes or develops instabilities.

\subsection{Transversal modes}

An important property of the chiral permittivity piece, $\Delta \varepsilon^{il}(\omega,\mathbf{k})$, is that it contributes only to the transverse sector of the dielectric response because of 
$k^i \, \Delta \varepsilon^{il} = 0$, a consequence of contracting the symmetric product $k^i k^j$ with the antisymmetric Levi-Civita symbol, $\epsilon^{ilj}$. Thus, the chiral contribution does not affect the longitudinal part of the dielectric tensor, which governs the behavior of electrostatic oscillations, such as the Langmuir waves.

In order to study the influence of the chiral term on the plasma transversal modes, we consider propagation along the $z$-direction, $\mathbf{\bar k} = \bar k \hat{z}$, focusing only in the transversal components of the permittivity matrix \eqref{dieletric_permm}. Relying on the isotropic property of the Maxwell's distribution, one writes the transversal dielectric permittivity matrix as
\begin{eqnarray}
\varepsilon_{\perp} = \varepsilon_d  \, \mathbf{I}_{2} + i \frac{\bar V_0\bar k}{\bar\omega^2}  \, \mathbf{J}_{2} ,
\quad
\mathbf{J}_{2} =
\begin{pmatrix}
 0 & 1 \\
-1 & 0
\end{pmatrix},
\label{eq:dieletric_permm_trans}
\end{eqnarray}
where $\varepsilon_d$ is the conventional finite temperature dielectric permittivity, which, after some calculation, can takes on the form
\begin{eqnarray}
\varepsilon_{d} = 
1 + \frac{1}{(2\pi)^{3/2}} \frac{2\pi\sqrt{\pi}}{\gamma \bar k \bar\omega} \, Z(\zeta), \quad
\zeta = \frac{\bar\omega}{\sqrt{2}\gamma \bar k}.
\end{eqnarray}
The plasma dispersion function, $Z(\zeta)$, originally introduced by Fried and Conte~\cite{Fried_Conte1961}, 
\begin{equation}
Z(\zeta) = \frac{1}{\sqrt{\pi}} \int_{-\infty}^{\infty} \frac{e^{-t^{2}}}{t - \zeta}\, dt,
\end{equation}
plays a central role in plasma kinetic theory, with the integral understood in the sense of the Cauchy principal value. It encapsulates the effects of Landau damping, naturally providing both real and imaginary contributions to the dielectric response. Its analytic structure and asymptotic expansions constitute an essential tool for describing wave propagation and stability in plasmas.

As already mentioned, the main purpose of this work is to incorporate thermal corrections into the analysis of chiral cold plasmas. To this end, we examine the low-temperature limit of the plasma dispersion function,
\begin{eqnarray}
Z(\zeta) \;\sim\; - \sum_{\bar k=0}^{\infty} \frac{(2 \bar k-1)!!}{2^{\bar k}} \, \frac{1}{\zeta^{\,2\bar k+1}} = -\frac{1}{\zeta} \bar Z(\zeta),
\end{eqnarray}
and of the usual dielectric permittivity,
\begin{eqnarray}
\varepsilon_{d} =
1 - \frac{1}{\bar\omega^2} \, \bar Z(\zeta).
\end{eqnarray}
It should be noted that $\bar{Z}(\zeta)$ already incorporates the thermal corrections, while the damping effects are strongly suppressed in the low-temperature regime. Consequently, our analysis can be restricted to the instabilities driven solely by the chiral parameter.

\section{Dispersion relation}

The dispersion relation\footnote{It plays a central role in characterizing the propagation of electromagnetic modes in the plasma, since it encodes how the frequency $\omega$ depends on the wave vector $k$, and thus determines the phase and group velocities of the modes, as well as their stability properties.} emerges as the condition for nontrivial solutions—i.e., when the determinant of the wave operator in Eq.~\eqref{electric_wave2} vanishes. Since we are interested in transverse modes propagating along the $z$-direction, the electric field can be written as $\mathbf{\bar E} = \left(\bar E_x, \bar E_y, 0 \right)$. Then, by using the transversal dielectric permittivity in Eq.~\eqref{eq:dieletric_permm_trans} and implementing the condition that the wave operator $\Sigma$ must be singular, we arrive at the following relation:
\begin{eqnarray}
F(\bar \omega ) = \bar k^2 -\bar\omega^2\varepsilon_{d} \pm \bar V_0 \bar k = 0 .
\label{eq:dispersion-relation}
\end{eqnarray}
We emphasize that the effect of the chiral parameter on the dispersion relation depends on the sign of the coupling term, $\pm \bar V_0 \bar k$. We will show that this has a deeper implication on the type of these propagating modes.
We draw the reader's attention to the similarity between the dispersion relation in Eq.~\eqref{eq:dispersion-relation} and that obtained in Ref.~\cite{PhysRevLett.2.83}, which describe the Weibel's instabilities.
In this sense, we anticipate the emergence of instabilities in our current framework. However, unlike the instability identified by Weibel, which arises from anisotropy in the velocity distribution, the present instability is associated with the role played by the chiral parameter, which is responsible for the birefringence in the system.

The two branches (eigenvalues) obtained from the dispersion relation are associated with two eigenstates $\boldsymbol e_\pm$
\begin{equation}
\boldsymbol e_{\pm}=\frac{1}{\sqrt{2}}\left(\hat{\boldsymbol x}\pm i\,\hat{\boldsymbol y}\right),
\qquad
E_\pm=\boldsymbol e_\pm^\ast\cdot \boldsymbol E.
\end{equation}
These eigenstates are precisely the polarization states of the system: the branch with the ``$+$'' sign in \eqref{eq:dispersion-relation} corresponds to the right–circular mode ($\boldsymbol e_{+}$), named as RCP mode, while the ``$-$'' sign corresponds to the left–circular mode ($\boldsymbol e_{-}$), name as LCP mode.\footnote{The sign–mode pairing follows from the definition of $\boldsymbol e_\pm$ and from the antisymmetric structure of $\Sigma^{12}$.}

Physically, each branch obeys its own dispersion relation,
\begin{equation}
\bar\omega = \bar\omega_\pm(\bar k)
\quad\Longleftrightarrow\quad
\bar k = \bar k_\pm(\bar \omega),
\end{equation}
which implies distinct wave numbers and refractive indices,
\begin{equation}
\bar n_\pm(\bar \omega)=\frac{\bar k_\pm(\bar \omega)}{\bar \omega}.
\end{equation}
Consequently, different phase and group velocities are defined
\begin{equation}
v_{\mathrm{ph},\pm}(\bar \omega)=\frac{\bar\omega}{\bar k_\pm(\bar\omega)}=\frac{1}{\bar n_\pm(\bar\omega)},
\qquad
v_{\mathrm{g},\pm}(\bar\omega)=\frac{d\bar\omega_\pm}{d\bar k}.
\end{equation}
Thus, birefringence is directly manifested through the non-degeneracy of the eigenvalues in Eq.~\eqref{eq:dispersion-relation}: each polarization state ($\boldsymbol e_+$ or $\boldsymbol e_-$) experiences a distinct effective medium (refractive index), with different associated phase velocity.

When $\Sigma^{12}$ is complex, due to anisotropic effects, the  relation \eqref{eq:dispersion-relation} also determines the growth/damping rates specific to each polarization. In particular, it holds
\begin{equation}
\omega_\pm=\Re\omega_\pm+i\,\Im\omega_\pm,
\end{equation}
with $\Im\omega_\pm>0$ indicating exponential growth (instability) of the corresponding mode and $\Im\omega_\pm<0$ indicating damping. Therefore, even the presence or absence of instabilities may differ between branches, reinforcing that the eigenstates defined by \eqref{eq:dispersion-relation} carry inequivalent physics.

\section{Effective dielectric permittivity}

In plasma physics and in general anisotropic media, the dielectric tensor encodes how the medium responds to an applied electromagnetic field. In this sense, knowing the dielectric tensor is equivalent to knowing the polarization “fingerprint” of the system. The macroscopic polarization vector,
\begin{equation}
P_i = \varepsilon_0 \sum_{j} \chi_{ij} E_j,
\end{equation}
quantifies how strongly the plasma becomes polarized in response to each component of the electric field. Here, $\chi_{ij} = \varepsilon_{ij} - \delta_{ij}$ is the electric susceptibility tensor. In order to characterize the intrinsic electromagnetic response of an anisotropic plasma, it is natural to diagonalize the permittivity tensor $\varepsilon_{ij}$:
\begin{equation}
\varepsilon_{ij} \, e_j^{(m)} = \varepsilon^{(m)} \, e_i^{(m)},
\end{equation}
where $e_i^{(m)}$ is the natural polarization eigenvector associated with mode $m$, and $\varepsilon^{(m)}$ is the effective permittivity experienced by that polarization state, which allows to write an effective susceptibility\footnote{For each natural mode of the plasma, the corresponding effective susceptibility can then be defined as $\chi^{(m)} = \varepsilon^{(m)} - 1$,
whose real part measures the strength of the coupling between the medium and the field (i.e. the degree of polarization), while the imaginary part carries information about absorption or damping. This decomposition makes explicit that each polarization mode can probe different physical properties of the medium.}.

For the transversal modes, the transversal permittivity tensor $\varepsilon_{\perp}$ is given in Eq. \eqref{eq:dieletric_permm_trans}. Their natural modes, $e_{\pm}$, coincide with the eigenmodes of the wave operator $\Sigma(\bar\omega,\bar k)$, since $[\Sigma,\,\varepsilon_{\perp}]=0$. The effective permittivities (eigenvalues) corresponding to the two circular polarizations are 
\begin{equation}
\varepsilon_{\pm} = \varepsilon_d \mp \frac{\bar V_0 \bar k}{\bar\omega^2},
\label{eq:effec_permitt}
\end{equation}
with $\varepsilon_{+}$ and $\varepsilon_{-}$  corresponding to the right–circularly polarized (RCP) and left–circularly polarized (LCP) modes, respectively. The splitting between these two eigenvalues,
\begin{equation}
\Delta\lambda = 2\frac{\bar V_0\bar k}{\bar\omega^2},
\end{equation}
represents the amount of circular birefringence in the plasma and is directly responsible for polarization rotation (Faraday rotation).

Each eigenmode is associated with an effective susceptibility,
\begin{eqnarray}
\chi_{\pm} = \varepsilon_d - 1 \mp \frac{\bar V_0\bar k}{\bar\omega^2},
\label{eq:effec_susceptibility}
\end{eqnarray}
indicating that the plasma polarizes differently depending on the polarization state. The relative magnitude of the polarization vector with respect to the applied field,
\begin{equation}
f = \frac{|\mathbf{P}|}{\varepsilon_0 |\mathbf{E}|}
= \sqrt{(\varepsilon_d - 1)^2 + \frac{\bar V_0^2 \bar k^2}{\bar\omega^4}},
\end{equation}
provides a measure of the net coupling strength between the plasma and the external field.  

In summary, the diagonalization of the permittivity tensor not only reveals the natural polarization states of the plasma (circular polarizations in this case), but also shows explicitly how birefringence leads to distinct physical responses for each mode, such as different effective permittivities, susceptibilities, and polarization magnitudes.

\section{Numerical Results}
\label{sec:RESULTS}

In this section, we begin by analyzing the propagation and stability of the self-consistent plasma modes through the dispersion relation given in Eq.~\eqref{eq:dispersion-relation}. Subsequently, we examine the plasma’s ability to respond to external electric fields for each polarization state by analyzing the effective dielectric permittivity defined in Eq.~\eqref{eq:effec_permitt}.

\subsection{Dispersion relation solutions}
\label{sec:disper_rel}

\begin{figure}[t]
\begin{center}
\includegraphics[scale=0.65]{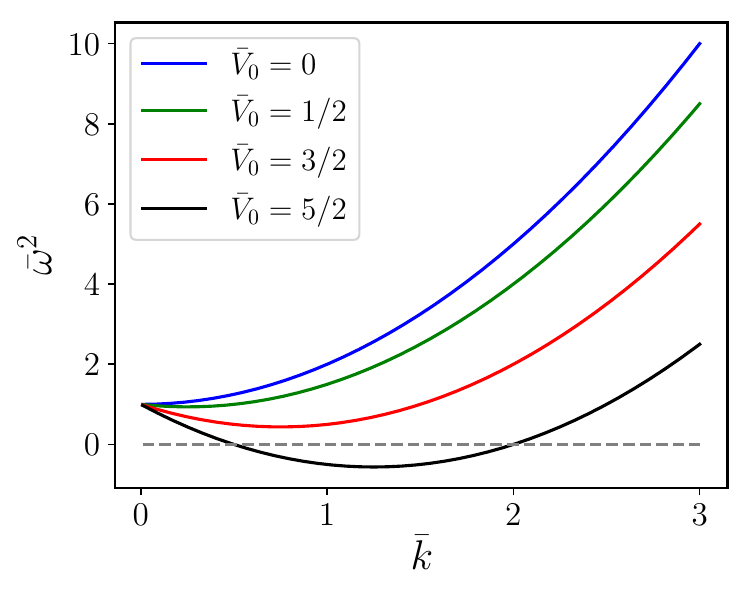}
\end{center}
\vspace{-0.5cm}
\caption{ Dispersion relation for LCP mode at $\gamma =0$}
\label{disper_rela_lcp_zero_temp}
\end{figure}

\begin{figure}[t]
\begin{center}
\includegraphics[scale=0.65]{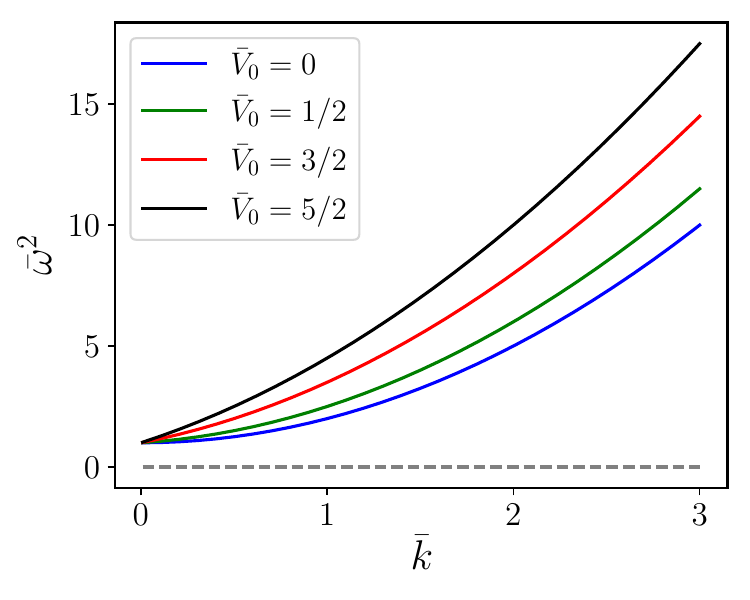}
\end{center}
\vspace{-0.5cm}
\caption{ Dispersion relation for RCP mode at $\gamma=0$}
\label{disper_rela_rcp_zero_temp}
\end{figure}

In Fig.~\ref{disper_rela_lcp_zero_temp}, we present the dispersion relation for the LCP mode at zero temperature. It is evident that the birefringence parameter \( \bar{V}_0 \) weakens the dispersion, deviating it from a monotonic behavior. Notably, for sufficiently large values of \( \bar{V}_0 \), there emerges a range of \( \bar{k} \) for which the frequency becomes purely imaginary, indicating that \( \bar{V}_0 \) induces instability through anisotropy. Furthermore, as \( \bar{V}_0 \) increases, the extent of the unstable region also grows.
In Fig.~\ref{disper_rela_rcp_zero_temp}, we display the dispersion relation for the RCP mode, which exhibits behavior opposite to that of the LCP mode. Due to the specific way in which this mode couples to the birefringent structure of the plasma, the dispersion relation becomes increasingly stiff as the birefringence parameter \( \bar{V}_0 \) grows. In contrast to the LCP mode, where \( \bar{V}_0 \) leads to a weakening of the dispersion and the emergence of instabilities, the RCP mode becomes more stable, with no range of \( \bar{k}_z \) giving rise to purely imaginary frequencies. Consequently, the RCP mode remains stable regardless of the strength of the anisotropy introduced by \( \bar{V}_0 \), highlighting a clear asymmetry between the two polarization states in the presence of chiral birefringence.

\begin{figure}[t]
\begin{center}
\includegraphics[scale=0.65]{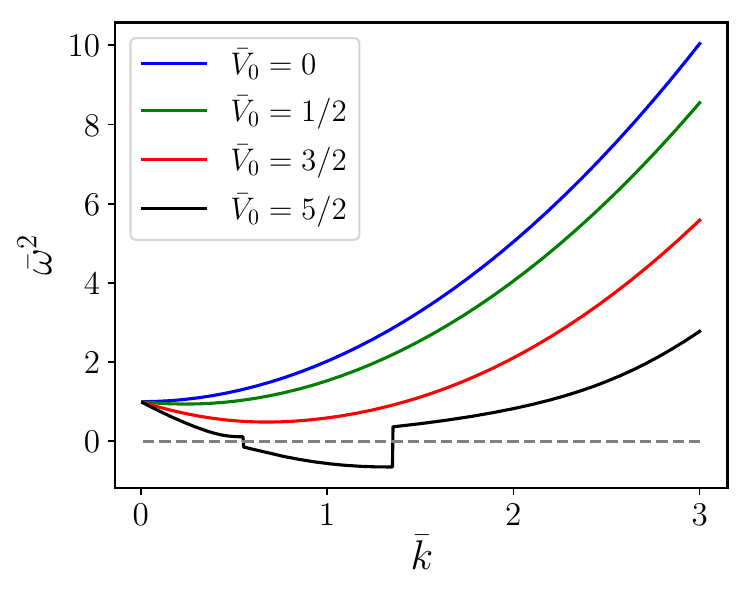}
\end{center}
\vspace{-0.5cm}
\caption{ Dispersion relation for LCP mode at $\gamma =0.2$}
\label{disper_rela_lcp_finite_temp1}
\end{figure}

In Fig.~\ref{disper_rela_lcp_finite_temp1}, we illustrate the effect of temperature on the dispersion relation of the LCP modes for $\gamma = 0.2$. In contrast to the birefringence parameter $V_0$, temperature acts to restore the oscillatory character of the LCP modes in the region where $\omega^2 < 0$. As the temperature increases, encoded in the parameter $\gamma$, the instability region gradually shrinks until it eventually disappears. However, increasing the birefringence parameter $V_0$ reactivates this instability region. This opposite behavior highlights the competitive interplay between temperature and birefringence: while $V_0$ drives the system toward instability, thermal effects act to suppress it.

\begin{figure}[t]
\begin{center}
\includegraphics[scale=0.65]{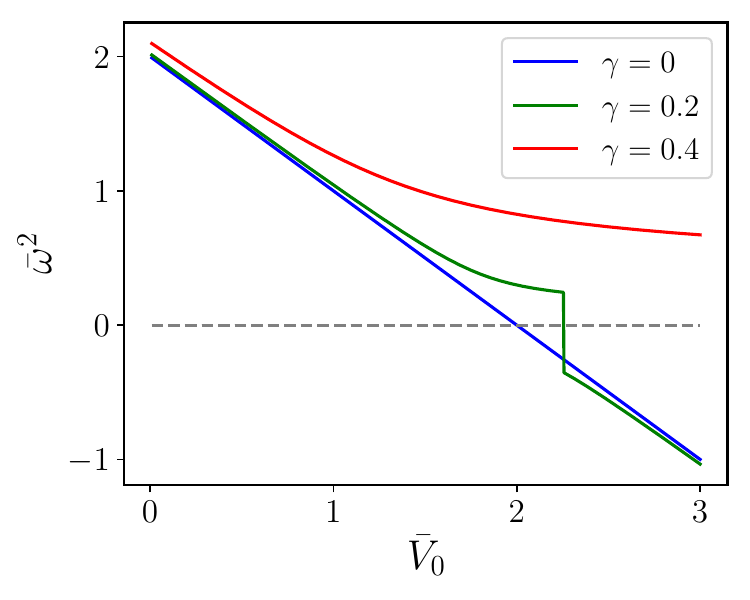}
\end{center}
\vspace{-0.5cm}
\caption{ Frequency behavior for LCP mode at $\bar k =1$}
\label{disper_rela_lcp_finite_temp2}
\end{figure}

To better illustrate the competitive interplay between the birefringence parameter and temperature, in Fig.~\ref{disper_rela_lcp_finite_temp2} we present the frequency behavior as a function of the birefringence parameter $\bar V_0$, for fixed $\bar k = 1$. At zero temperature ($\gamma = 0$), the frequency decreases almost linearly as $\bar V_0$ increases, making the system progressively less oscillatory and eventually driving it into an unstable regime where $\bar\omega^2 < 0$. The scenario changes once temperature effects are introduced ($\gamma \neq 0$). For instance, when $\gamma = 0.2$, the thermal contribution tends to stabilize the dynamics, forcing the frequency to remain real and delaying the onset of instabilities to larger values of $\bar V_0$. Nevertheless, as $\bar V_0$ continues to grow, the birefringence effect overcomes the stabilizing role of temperature and the instability region reappears. For a higher value, $\gamma = 0.4$, the stabilization becomes even more effective, extending the stable regime over a broader range of $\bar V_0$.

It is worth emphasizing that, since our analysis is restricted to the low-temperature regime, the accessible values of $\gamma$ are limited. In contrast, no such restriction applies to the birefringence parameter. Consequently, for sufficiently large $\bar V_0$, the destabilizing effect dominates, and the system can enter a strongly unstable regime, although such instabilities are typically short-lived. This behavior clearly demonstrates the delicate balance between birefringence, which tends to induce instabilities, and thermal effects, which act as a stabilizing mechanism.

\subsection{Transversal dielectric permittivity}
\label{sec:permittivity}

To analyze the plasma's electric response, we consider the effective permittivities defined in Eq.~\ref{eq:effec_permitt}. For clarity, we begin by taking the zero-temperature limit, $\bar Z(\zeta)=1$, in which case the effective permittivities reduce to
\begin{equation}
\varepsilon_{\pm} = 1 - \frac{1}{\bar{\omega}^2} \mp \frac{\bar V_0 \bar k}{\bar{\omega}^2}.
\end{equation}

For the right-hand circularly polarized (RCP) mode, associated with $\varepsilon_{+}$, the plasma electrons oscillate collectively around the characteristic frequency $\bar\omega$, but the presence of the term $\bar V_{0}\,\bar k/\bar\omega^{2}$ modifies this response. Since both $\bar V_0$ and $\bar k$ are positive, this term acts in the same direction as the oscillation, enhancing the coupling between the rotation imposed by the external field and the motion of the electrons. This means that the electrons adjust their motion to follow the RCP excitation more efficiently, resulting in a stronger response. Therefore, the effect is a relative amplification of the plasma response in this circular mode, directly controlled by the intensity of the coupling $\bar V_{0}\,\bar k$.

For the left-hand circularly polarized (LCP) mode, associated with $\varepsilon_{-}$, the same term appears with opposite sign, leading to a reorganization of the electrons in the opposite direction to the natural collective oscillation. This interpretation, whereby a positive term such as $\displaystyle \bar V_0 \bar k /\bar\omega^2$
acts in opposition to the usual screening contribution, is conceptually analogous to the phenomenon of
“antiscreening” observed in anisotropic plasmas. In such systems, the response to the external field is
not attenuated but rather enhanced in certain directions, as demonstrated in QED and QCD plasma studies
(e.g., Birse \textit{et al.})~\cite{Birse2003Screening}.
 
\begin{figure}[t]
\begin{center}
\includegraphics[scale=0.65]{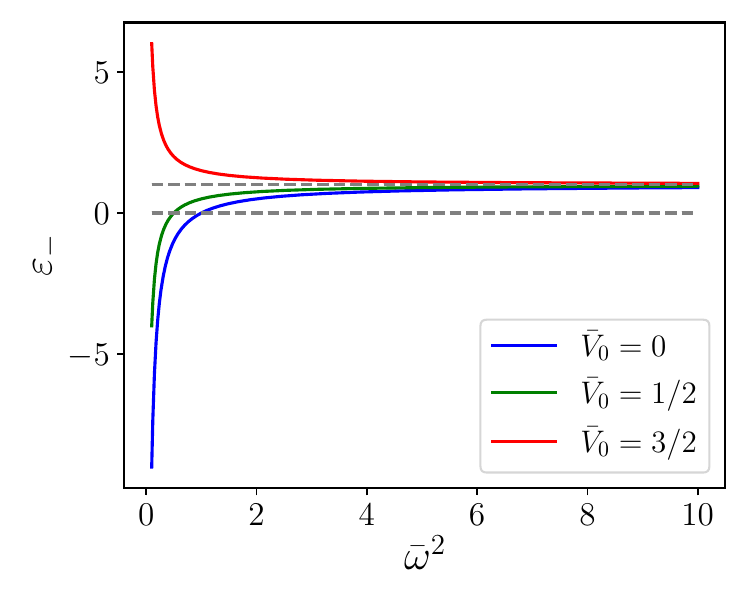}
\end{center}
\vspace{-0.5cm}
\caption{ Dielectric permittivity for LCP mode at $\gamma =0$ and $\bar k=1$}
\label{plot:permitt_lcp_zero_temp}
\end{figure}

In Fig.~\ref{plot:permitt_lcp_zero_temp}, we show that for $\bar{k}=1$, increasing $\bar V_0$ drives the plasma response from opposing the external electric field to becoming aligned with it.

Under certain combinations of $\bar\omega$, $\bar V_{0}$ and $\bar k$, the corrective term can exactly cancel the collective contribution $1/\bar\omega^{2}$, causing the plasma response to the LCP mode to vanish. Physically, this corresponds to a situation where the electrons reach a configuration in which their oscillations no longer follow the LCP excitation, resulting in an absence of plasma response for this mode. At zero temperature, $\gamma=0$, the plasma exhibits no response to the LCP mode when $\bar{k} = \bar V_{0}^{-1}$, a condition that is frequency independent and effectively mimics a vacuum. Thus, the role of $\bar V_{0}$ is crucial: it not only introduces an asymmetry between RCP and LCP, but can also completely suppress the interaction for left-hand circular polarization.

In order to analyze the temperature effect on the dielectric permittivity we rewrite the Eq.~\ref{eq:effec_permitt} as
\begin{equation}
\varepsilon_{\pm} = 1 - \frac{\bar Z(\zeta)}{\bar\omega^2} \mp \frac{\bar V_0 \bar k}{\bar\omega^2},
\label{eq:effec_permitt2}
\end{equation} 

The inclusion of the thermal correction through the function $\bar Z(\zeta)$ modifies the physical behavior of the effective permittivities in Eq.~\ref{eq:effec_permitt} and its rigid structure is softened: the plasma term is now replaced by $\bar Z(\zeta)/\bar{\omega}^2$, which depends on both the frequency $\bar{\omega}$ and the scaled thermal parameter $\gamma$. Physically, the function $\bar Z(\zeta)$ accounts for the smearing of the electron distribution due to thermal motion. As the temperature increases, deviations of $\bar Z(\zeta)$ from unity modify the balance between the standard plasma term and the birefringent contribution. For the RCP mode, associated to $\varepsilon_{+}$, the thermal effects and the birefringence parameter do not modify the plasmonic character of the permittivity, since the
term $-1/\bar{\omega}^2$ remains negative. This ensures that the plasma
response continues to oppose the external electric field, preserving the usual
screening behavior characteristic of a plasma.

For the LCP mode, associated to $\varepsilon_{-}$, the plasma response results from the
competition between two distinct contributions. The factor
$\bar{Z}(\zeta)/\bar{\omega}^2$ drives the electrons to oscillate in such a way
as to oppose the external electric field, maintaining the standard screening
behavior typical of a plasma. In contrast, the term
$\bar{V}_{0}\bar{k}/\bar{\omega}^2$ acts in the opposite direction, favoring a
response aligned with the applied field, antiscreening effect. The overall behavior of the plasma is
therefore determined by the balance between these competing mechanisms, with
the birefringence parameter $\bar V_0$ controlling the extent to which the
usual screening response is weakened or even reversed.

\begin{figure}[t]
\begin{center}
\includegraphics[scale=0.65]{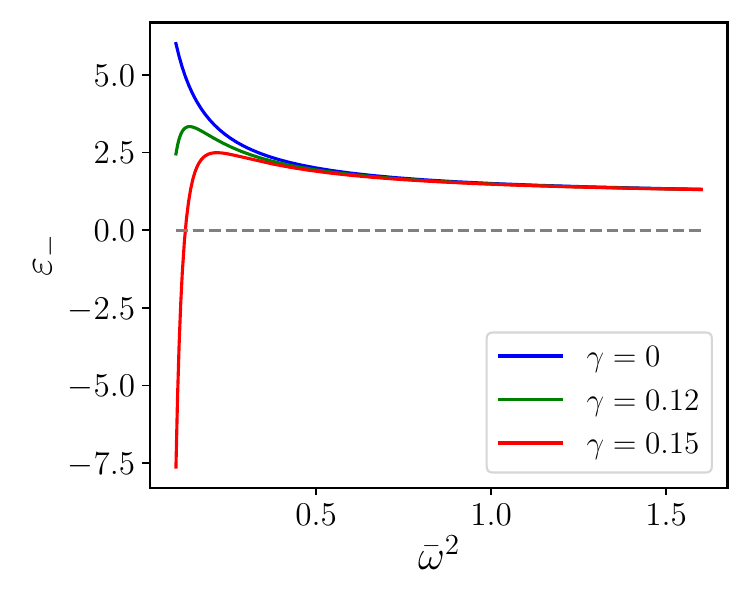}
\end{center}
\vspace{-0.5cm}
\caption{ Dielectric permittivity for LCP mode at $\bar V_{0} =3/2$ and $\bar k=1$}
\label{plot:permitt_lcp_temp3}
\end{figure}

In Fig.~\ref{plot:permitt_lcp_temp3}, we illustrate the impact of thermal effects
on the permittivity of LCP modes for $\bar V_0 = 3/2$. At zero temperature
($\gamma = 0$), the contribution from $\bar V_0$ dominates over the usual plasma
screening term, leading to a response that aligns with the external field rather
than opposing it. As the temperature increases, however, the factor
$\bar Z(\zeta)$ grows above unity, enhancing the screening contribution. This
progressively counteracts the field-strengthening effect of $\bar V_0$, and at
sufficiently high temperatures, the plasma recovers its standard behavior,
opposing the external electric field in the usual plasmonic manner. Thus, the
thermal effects serve to restore the conventional screening response of the
plasma, even in the presence of a strong birefringence parameter.

\subsection{Polarization Asymmetry Factor (PAF)}

The ratio between the LCP and RCP permittivities,
\begin{equation}
\varepsilon_r = \frac{\bar\omega^2 - \bar Z(\zeta) + \bar V_0 \bar k}{\bar\omega^2 - \bar Z(\zeta) - \bar V_0 \bar k},
\end{equation}
provides a direct measure of the asymmetry in the plasma response induced by the
birefringence parameter $\bar V_0$, named here as polarization asymmetry factor (PAF). Values of $\varepsilon_r$ differing from unity
indicate that the two circular polarizations experience distinct effective forces:
while the LCP mode tends to align with the field due to $\bar V_0$, the RCP mode
remains dominated by the standard screening contribution from $\bar Z(\zeta)$. 
By analyzing the frequency and temperature dependence of $\varepsilon_r$, one can
quantify how the birefringence modifies the balance between screening and
field-alignment effects, identify conditions under which one polarization is
suppressed or enhanced relative to the other, and explore the onset of unusual
plasma behavior such as polarization-dependent transparency or absorption.

\begin{figure*}[t]  
    \centering

    \begin{subfigure}{0.32\textwidth}
        \centering
        \includegraphics[scale=0.45]{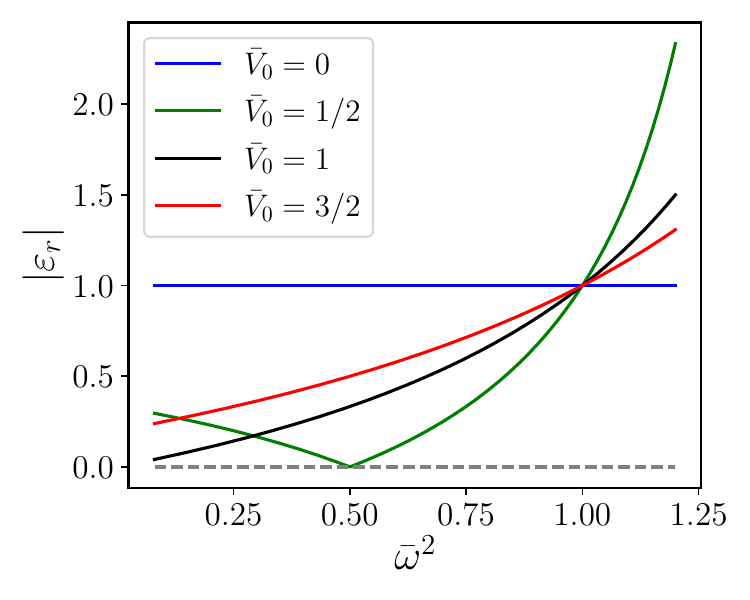}
        \caption{}
        \label{fig:paf1}
    \end{subfigure}
    \hfill
    \begin{subfigure}{0.32\textwidth}
        \centering
        \includegraphics[scale=0.45]{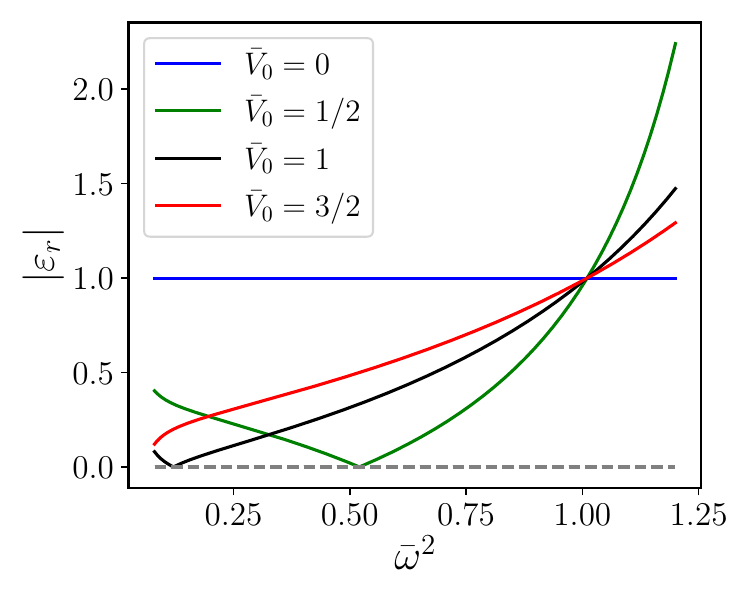}
        \caption{}
        \label{fig:paf2}
    \end{subfigure}
    \hfill
    \begin{subfigure}{0.32\textwidth}
        \centering
        \includegraphics[scale=0.45]{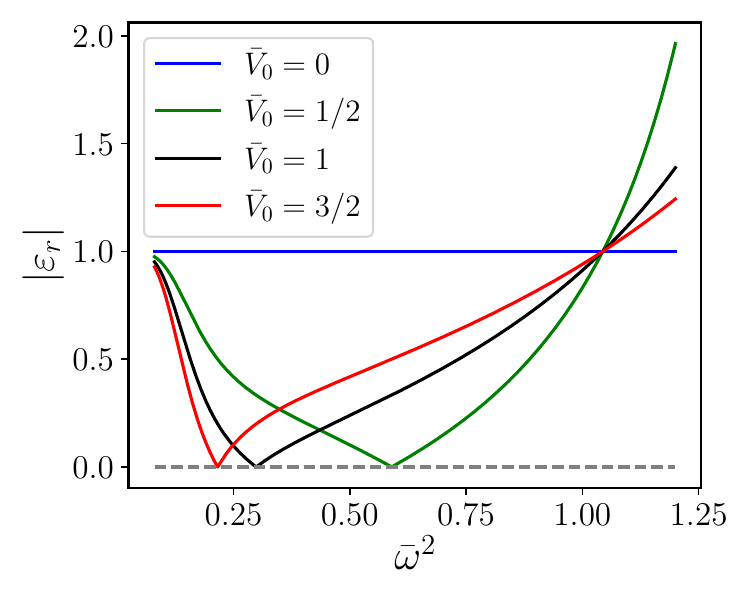}
        \caption{}
        \label{fig:paf3}
    \end{subfigure}

    \caption{Polarization asymmetry factor for several birefringence parameters $\bar V_0$ : (a) for 
    $\gamma = 0$, (b) $\gamma =0.1$, and (c) $\gamma = 0.2$.}
    \label{fig:paf}
\end{figure*}

In Fig.~\ref{fig:paf}, we present the dielectric response ratio between LCP and RCP modes
for three temperatures and four different values of $\bar V_0$, with $\bar k=1$.
The general trend shows that the plasma response in the LCP mode is weaker than
in the RCP mode, as indicated by $\varepsilon_r < 1$, up to the characteristic
frequency $\bar{\omega}^2 = 1$. Beyond this point, the situation is
reversed, and the LCP response becomes stronger than the RCP one. When the
screening contribution dominates over the antiscreening effect encoded in the
$\bar V_0$ parameter for the LCP mode, the ratio approaches zero,
$|\varepsilon_r| \to 0$. Conversely, when the screening is suppressed by the
antiscreening contribution, the ratio increases above unity. This competition
is clearly visible in Fig.~\ref{fig:paf1}, where the screening dominates for
$\bar V_0 = 1/2$, but is progressively suppressed for larger values of
$\bar V_0$. As the temperature increases through the parameter $\gamma$, the
screening contribution is enhanced, eventually recovering its dominance over
the antiscreening effect, as illustrated in Figs.~\ref{fig:paf2} and \ref{fig:paf3}.

\section{Conclusions and Perspectives} 
\label{sec:conclusion}
In this work, we investigated the thermal corrections to the dielectric response of a chirally birefringent plasma, described by the classical Vlasov equation coupled to a Maxwell-Carroll-Field-Jackiw electrodynamics with a purely timelike background $V_0$, which plays the role of an effective proxy for the chiral chemical potential $\mu_5$ that a genuine imbalance between right- and left-handed fermions would produce. This framework offers a direct, kinetic-theory way to incorporate parity-odd birefringence into the plasma response without having to solve the full chiral kinetic theory. Importantly, the chiral contribution to the dielectric tensor, Eq.~\eqref{dieletric_permm_extra}, affects only the transverse sector, leaving the longitudinal (Langmuir) modes completely unaffected.

By diagonalizing the wave operator and deriving the system's dispersion relation, Eq.~\eqref{eq:dispersion-relation}, we found that the two circular polarizations respond to the chiral parameter in markedly asymmetric ways. The LCP branch is progressively softened as $\bar V_0$ increases, developing a band of wave numbers over which the frequency becomes purely imaginary, signaling a genuine instability driven entirely by the chiral asymmetry rather than by Landau damping or velocity-space anisotropy, as in the Weibel instability. The RCP branch, in contrast, is stiffened by $\bar V_0$ and remains stable for every value of the chiral parameter and wave number examined here. Raising the temperature, encoded in $\gamma = v_T/c$, counteracts the destabilizing effect of $\bar V_0$ on the LCP branch, shrinking and eventually closing its instability window; however, for sufficiently large $\bar V_0$ the destabilizing effect always overcomes the thermal correction accessible in our low-temperature treatment, so temperature delays rather than removes the onset of the instability.

The same asymmetry is reflected in the effective transverse permittivities $\varepsilon_{\pm}$, Eq.~\eqref{eq:effec_permitt}. For the RCP mode, the chiral term adds constructively to the standard thermal screening, reinforcing the usual plasmonic response and recovering the ordinary plasma behavior~\cite{PhysRevResearch.4.L022004}; the no-response (vacuum) limit is reached only asymptotically, as $\bar\omega \rightarrow \infty$. For the LCP mode, the same term enters with the opposite sign, generating an antiscreening contribution that competes with the thermal screening encoded in $\bar Z(\zeta)$. At low temperature this competition can suppress the response entirely: the plasma exhibits no net polarization at $\bar k = \bar V_0^{-1}$, for any frequency, effectively mimicking vacuum propagation, while raising the temperature restores the ordinary screening behavior. We stress that antiscreening is a comparatively rare phenomenon in plasma physics, more commonly associated with quantum effects~\cite{PhysRevD.89.034506,PhysRevE.87.033105}, anisotropic velocity distributions~\cite{Birse2003Screening}, or strong magnetic fields~\cite{Shokri2004}; here it emerges purely from the interplay between the chiral parameter and thermal corrections in an otherwise isotropic plasma. We also reinforce that $V_0$ and Landau damping act through distinct channels: Landau damping stems from the imaginary part of $Z(\zeta)$, while $V_0$ contributes a real term to the permittivity, responsible for the RCP/LCP splitting. Since Landau damping is strongly suppressed in the low-temperature regime considered here, the instability and the screening/antiscreening asymmetry reported in this work originate solely from $V_0$, rather than from any modification of the kinetic damping mechanism.

These results acquire concrete physical relevance whenever a sizable chiral asymmetry coexists with a relativistic, strongly magnetized plasma, precisely the situation expected in the gap regions of pulsar and magnetar magnetospheres, where pair cascades can generate an appreciable chiral chemical potential $\mu_5$~\cite{Gorbar:2021tnw}. Two qualitatively distinct, in principle observable, consequences follow from our analysis. First, the selective instability of the LCP branch implies that a chirally asymmetric magnetospheric plasma preferentially amplifies one circular polarization over the other, providing a kinetic-theory counterpart to the chiral-plasma-instability mechanism invoked as a possible source of the circularly polarized radio-to-near-infrared emission of magnetars, with a tentative connection to the still unexplained polarization properties of fast radio bursts~\cite{10.1093/nsr/nwae293, Feng:2022fap, Jiang:2024nnn}. Second, the distinct refractive indices $\bar n_{\pm}(\bar\omega)$ of the two polarizations (Sec.~\ref{sec:disper_rel}) translate into different phase and group velocities, so that a pulse crossing a chirally asymmetric region of the magnetosphere would accumulate a small but finite time delay between its LCP and RCP components as it propagates -- a birefringence-induced analogue of the dispersion-measure and rotation-measure delays already used to characterize pulsar and fast-radio-burst signals. Since both effects strengthen with $\bar V_0$ and are damped by $\gamma$, their presence, strength, or absence would in principle encode information about both the chiral charge density and the thermal state of the emitting pair plasma. Turning this qualitative picture into a quantitative prediction, however, requires mapping the phenomenological parameter $\bar V_0$, and the corresponding value of $\gamma$, onto an actual chiral chemical potential, magnetic field, and light-crossing time for a given magnetospheric region; we leave this quantitative estimate for future work.

Our results also provide a natural starting point for exploring the reheating of chirally asymmetric plasmas. Within the present effective description, $\bar V_0$ measures the free energy stored in the chiral imbalance, and the LCP instability is the channel through which this free energy is transferred to electromagnetic fluctuations. Beyond the linear regime, the amplified modes are expected to grow until nonlinear effects set in, at which point wave-particle interactions return part of this energy to the plasma particles, broadening their distribution function and raising the temperature, while the remaining part is stored in helical magnetic fields, as in the chiral plasma instability~\cite{Akamatsu:2013pjd, Boyarsky:2011uy}. Since we have shown that increasing $\gamma$ shrinks and eventually closes the LCP instability window, this heating should act as a self-regulating mechanism: the instability heats the plasma until the temperature reaches the threshold set by $\bar V_0$, beyond which the unstable band disappears. In this picture, $\bar V_0$ not only triggers the instability but also controls the energy available for reheating and the temperature at which the process saturates. We stress that our linear analysis treats the equilibrium temperature as a fixed external parameter, set by the environment (e.g., pair cascades, magnetic reconnection, or shocks) rather than by the instability itself. Describing the time evolution of the temperature, together with the depletion of $\bar V_0$ as the chiral imbalance is converted into fields and heat, requires a quasilinear or fully nonlinear kinetic treatment. This reheating scenario, relevant both to magnetospheric pair plasmas and to the chirally asymmetric primordial plasma~\cite{Tashiro:2012mf, Boyarsky:2011uy}, will be the subject of a forthcoming work.

Several simplifications adopted here call for future extensions. Collisional effects were neglected throughout; since collisions are generally expected to regularize the dielectric response and damp both polarization branches, including them -- for instance through a relaxation-time (BGK-like) collision term -- would clarify how robust the chiral instability and the antiscreening effect remain once dissipation is restored. Likewise, the pair plasma populating pulsar and magnetar gaps is ultrarelativistic, whereas the present analysis rests on a non-relativistic, classical Vlasov equation with a Maxwell-Boltzmann equilibrium; extending the formalism to a relativistic, or genuinely chiral, kinetic treatment, and letting the chiral chemical potential evolve self-consistently with the electromagnetic fields rather than being fixed externally through $V_0$, is a natural next step toward a quantitatively reliable astrophysical application. We plan to address these extensions, together with the mapping between $\bar V_0$ and $\mu_5$ discussed above, in forthcoming work.

\section*{Acknowledgements}

The authors would like to thank Prof. Gast\~ao Krein for comments about the progress of this manuscript. 
Carlisson Miller gratefully acknowledges the hospitality of the Institute of Theoretical Physics (UNESP). M.M.F. is supported by CNPq/Produtividade 317048/2023-6, CNPq/Universal/420896/2025-2, and FAPEMA/INFRA-15806/25. M.M.F. and F.S.R. are indebted to CAPES/Finance Code 001

\bibliographystyle{unsrt}
\bibliography{refs}


\end{document}